\documentclass{vgtc}                          

\graphicspath{{figures/}{pictures/}{images/}{./}} 

\usepackage{times}                     

\usepackage{tabu}                      
\usepackage{booktabs}                  
\usepackage{lipsum}                    
\usepackage{mwe}                       
\usepackage{cite}
\usepackage{mathptmx}                  

\onlineid{1007}

\vgtccategory{Research}

\vgtcinsertpkg

\title{AreaCatcher: Microgesture-Based Quasi-mode Parallel Multi-selection\\for Gaze+Pinch}

\author{Jinwook Kim\thanks{e-mail: jinwook.kim31@gmail.com}\\ %
        \scriptsize KAIST %
\and Chaeeun Lee\thanks{e-mail: chaeun4350@gmail.com}\\ %
     \scriptsize KAIST %
\and Hemant Bhaskar Surale\thanks{e-mail: Hemant.surale@gmail.com}\\ %
     \scriptsize University of Waterloo %
\and Seokjun Kang\thanks{e-mail: seokjunkang97@gmail.com}\\ %
     \scriptsize KAIST %
\and Sang Ho Yoon\thanks{e-mail: sangho@kaist.ac.kr}\\ %
     \scriptsize KAIST %
\and Jeongmi Lee\thanks{e-mail: jeongmi@kaist.ac.kr, Corresponding Author}\\ %
     \scriptsize KAIST %
\and Ken Pfeuffer\thanks{e-mail: ken@cs.au.dk, Corresponding Author}\\ %
     \scriptsize Aarhus University}

\teaser{
  \centering
  \includegraphics[width=\linewidth]{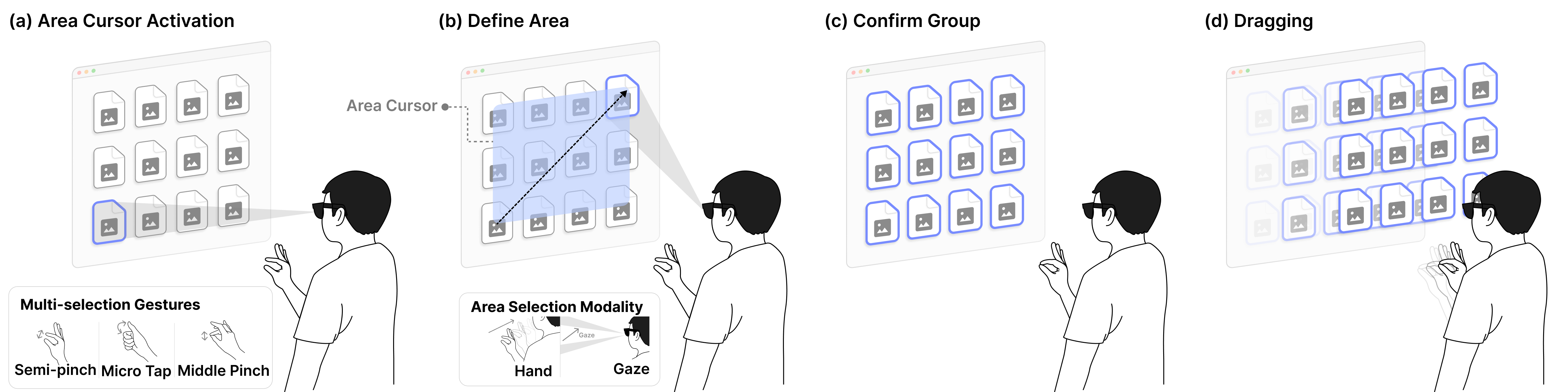}
  \caption{Semi-pinch based AreaCatcher for area selection of image files. (a) The user directs their gaze toward the first anchor file and performs a semi-pinch gesture with the dominant hand (DH) to activate the area cursor. (b) The user defines the area by shifting their gaze to the second anchor, located at the upper-right corner, so that the area cursor includes all target image files. (c) The selection process is finalized as the user executes a full pinch gesture to confirm the group selection. (d) Users can drag objects to the desired position by maintaining a pinch and moving their hand, following the default Gaze+Pinch interaction. In this paper, we introduce six techniques that combine three multi-selection gestures with two area selection modalities.}
  \label{fig:teaser}
}

\abstract{
Multi-target interaction is essential to better support productivity in XR, yet the standard Gaze+Pinch model lacks seamless support for parallel multi-selection. Furthermore, while microgestures expand input expressivity, their practical integration with the primary Gaze+Pinch paradigm remains a critical gap in current research. To address this gap, we propose AreaCatcher, a set of techniques for entering quasi-modes and specifying a target area using eyes and hands alone. In a systematic user evaluation, we investigated the design space of three quasi-modes (semi-pinch, microgesture tap, and middle-finger pinch) paired with two area-selection approaches (hand-, gaze-pointing). The results revealed a clear speed-accuracy trade-off: the semi-pinch was the fastest but prone to false activations, and users strongly preferred pairing it with gaze-driven area definition, which maximized usability and significantly reduced hand movement, errors, and physical effort. We demonstrate its utility in rapid file management and object control scenarios. Overall, AreaCatcher advances XR productivity through efficient multi-target manipulation.
} 


\begin{document}
\firstsection{Introduction}
\maketitle
Extended Reality (XR) holds significant potential for productivity-driven tasks. It can provide a more ergonomic, comfortable, and focused environment that enhances our productivity in domains such as design~\cite{Zhang25}, document editing~\cite{Luo25}, and 3D modeling~\cite{2019tabletinvr}. These scenarios typically demand richer, more expressive user interfaces (UIs) than casual usage, enabling users to readily access a wide variety of commands and tools ~\cite{laviola20173d}. While traditional input devices such as handheld controllers afford this through physical buttons and joysticks, recent XR head-mounted displays (HMDs) increasingly rely on hand and gaze inputs as their primary interaction methods~\cite{pfeuffer2024design, pfeuffer2017gazeP}. However, such UIs primarily depend on the pinch gesture; while effective for basic actions such as selecting and dragging objects, they fall short of supporting the comprehensive set of interactions required for productivity-focused tasks~\cite{Franco24}.

One common productivity task in XR is selecting multiple files, images, and other objects. To manage multiple objects effectively, two primary approaches exist: serial and parallel multi-selection. Recent work has initiated research in gesture-based serial multi-selection (adding items one by one)~\cite{kim2025pinchcatcher, bashar2026eyes}. It extends the Gaze+Pinch interaction paradigm with a semi-pinch gesture (index and thumb held close without full contact) to switch to a quasi-mode, in which users can add items sequentially. While this approach shows high utility for a few scattered targets (e.g., 2-6 targets), it quickly becomes inefficient and physically demanding for larger sets~\cite{wu2023point}. In contrast, parallel multi-selection allows users to simultaneously group numerous clustered targets with a single spatial definition~\cite{zhang2023multi, lee2016tunnelslice, li2024swarm}. This parallel approach improves productivity by drastically reducing repetitive actions and physical fatigue. Despite these advantages, the standard Gaze+Pinch paradigm lacks a seamless mechanism for parallel multi-selection and performs poorly in scenarios requiring massive object management.

Microgestures--subtle, low-effort finger movements--offer a way to extend pinch gestures with auxiliary actions that do not interfere with the primary task~\cite{Joshi23, kin2024stmg}. For example, changing camera filters or zooming in with the middle finger while clicking a picture~\cite{Sharma19, Joshi23}, or using additional finger input while pointing~\cite{Vogel05}, demonstrates the potential to render existing UIs more expressive. While previous work has primarily considered combinations of microgestures alone~\cite{shi2024experimental, Joshi23}, a critical gap remains in integrating them with the primary Gaze+Pinch model for area selection~\cite{pfeuffer2024design}. Without exploring this connectivity, the practical viability of these microgestures in actual XR workspaces remains severely limited~\cite{Franco24}.

To improve the current Gaze+Pinch paradigm for robust parallel multi-selection tasks, it is imperative to understand the performance and ergonomics of combining auxiliary micro-gestures with spatial area definition. In this paper, we present AreaCatcher, an interaction technique for parallel multi-selection using gaze and microgestures, with an evaluation of its seamless integration with the standard Gaze+Pinch paradigm (Figure~\ref{fig:teaser}). The design of AreaCatcher builds upon the conventional area selection technique commonly used in 2D platforms for familiarity~\cite{jarvi2016one, wills1996selection}. It involves two key steps: (1) a mode switch that shifts the system from a single-target pinch command to an area-selection mode, and (2) a spatial mapping method to catch an area by specifying two boundary points.

Although previous research offers a rich vocabulary of microgestures~\cite{kin2024stmg, kim2026align, lee2025Facilitating}, these variations have not yet been evaluated in the area-selection context or in conjunction with gaze-based interaction. To systematically explore this design space, we examine three quasi-modes for entering area selection: \textit{Semi-pinch} (index and thumb held close without full contact~\cite{kim2025pinchcatcher, zhu2023pinchlens}), \textit{Micro-tap} (thumb tapping the underside of the index finger~\cite{kin2024stmg, kim2025t2iray}), and \textit{Middle-pinch} (a pinch performed with the middle and thumb fingers~\cite{shi2024experimental, surale2019experimental}). Given our focus on the Gaze+Pinch interaction context, we pair each quasi-mode with two candidate techniques for specifying the area that avoid introducing new input commands: \textit{hand-driven area definition}, which involves pointing and moving the hand from one corner to the diagonal opposite~\cite{shi2023exploring, shi2024experimental, wu2023point}, and \textit{gaze-driven area definition}, where the user directs gaze from one corner of the region to its diagonal opposite~\cite{shi2023exploring}. Afterward, a full pinch confirms the selection, enabling the simultaneous manipulation of all targets within the defined area. In this study, we aim to address two primary research questions: \textit{(1) How do different microgesture-based quasi-modes and area selection modalities (gaze vs. hand) affect the overall performance and ergonomics of multi-target selection?} and \textit{(2) How compatible are these techniques when integrated into the Gaze+Pinch interaction model for seamless mode transitions?}

To address these research questions, we conducted a user study comparing six conditions (3 quasi-modes × 2 area-selection modalities) in a task where participants grouped and moved targets on a floating 2D window under varying target densities (3x3, 4x4, and 5x5). As a result, regarding task speed, the semi-pinch method was the fastest for both mode transitions and overall task completion, while the middle-pinch was faster than the micro-tap specifically for mode transitions. However, the micro-tap yielded the fewest errors, followed by the middle-pinch and then the semi-pinch. For area definition, although no significant time differences emerged between gaze- and hand-based methods, the hand-based approach produced increasingly more errors at higher densities, culminating in significantly more errors than the gaze-based method at the highest density level. Qualitatively, participants rated the semi-pinch as the most favorable method overall, noting that it required the least physical and perceived effort.

These findings highlight a clear speed–accuracy trade-off: semi-pinch favors efficiency, while micro-tap and middle-pinch provide higher accuracy. XR applications can therefore adopt the technique that best matches their demands, or even offer multiple methods, since semi-pinch does not conflict with the others. For area selection, gaze consistently reduced errors and physical effort, making it the recommended choice, except in environments with many potential visual distractors. Overall, these techniques show potential for the rapid manipulation of multiple targets, suggesting new possibilities for improving productivity in XR. For instance, as we demonstrate through our prototype file application, AreaCatcher allows users to quickly move large groups of targets between windows in an unprecedented, fluid, and dynamic manner.


In sum, our main contributions are:
\begin{itemize}
  \item We introduce AreaCatcher, a parallel multi-selection technique extending Gaze+Pinch via three microgesture-based mode-switching and two area-selection modalities.

  \item We demonstrate its integration with the Gaze+Pinch paradigm, enabling seamless transitions from area selection to subsequent manipulations such as translation.
  
  \item We demonstrate the practical utility of AreaCatcher for efficient multi-target manipulation through example applications, such as large-scale file management and multi-object control.
\end{itemize}


\begin{figure*}
  \includegraphics[width=0.95\textwidth]{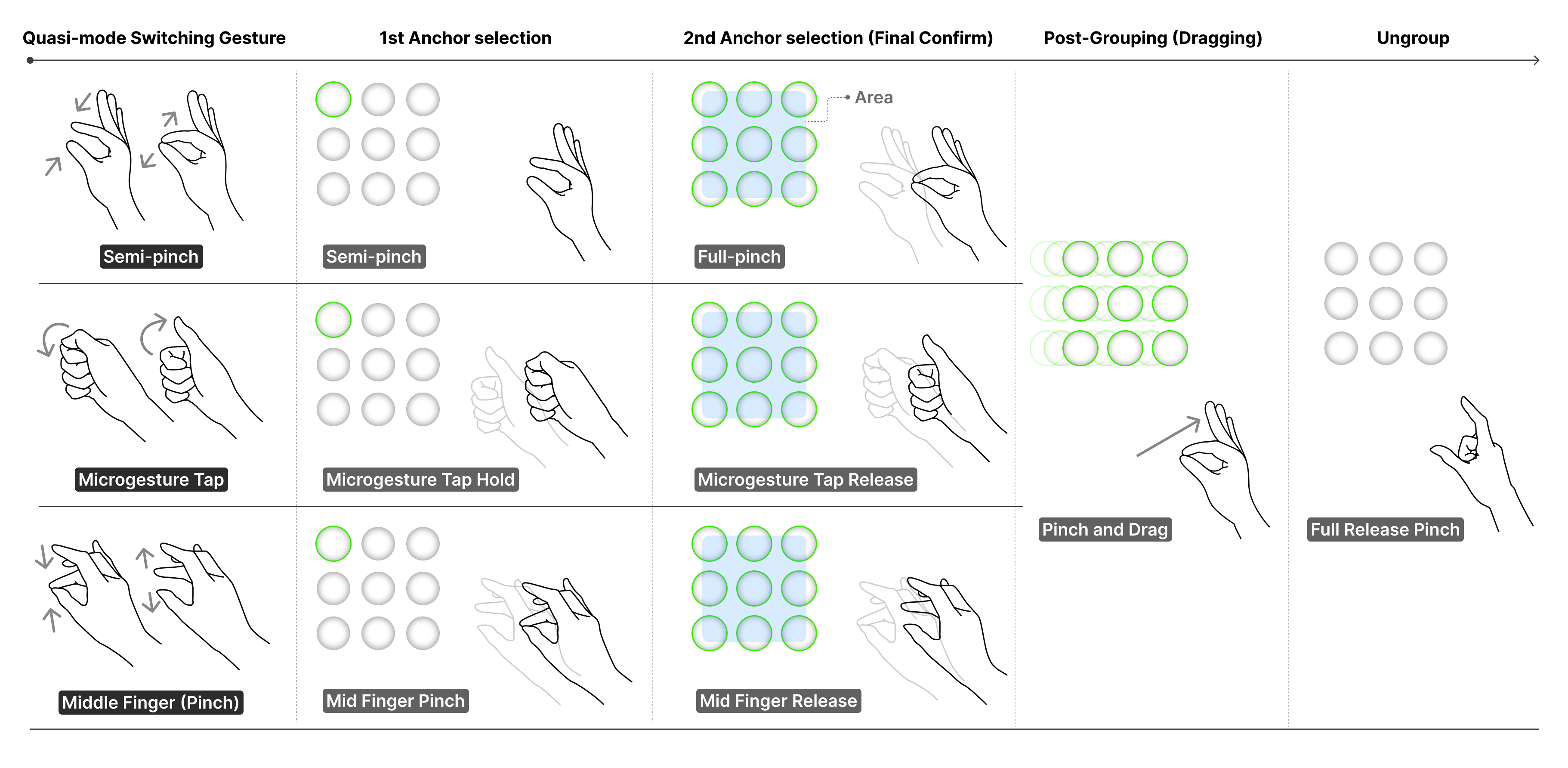}
  \centering
  \caption{Mode switching methods, illustrated with the hand-driven area selection modality. Rows correspond to the three quasi-modes, and columns show each step in the interaction sequence. Users first gaze at the anchor target and perform an activation gesture (semi-pinch, micro-tap, or middle-pinch), holding it until the group is defined. After setting the area cursor, they confirm the grouping with a full pinch, tap-release, or middle-pinch release. Once grouped, targets can be dragged using indirect hand input and released with a full pinch.}
  \label{fig:tech}
\end{figure*}

\section{Related Work}
\subsection{Multi-Target Interaction}
Both serial and parallel types of multi-selection are important to accommodate diverse computing environments. While the serial selection works well for a few targets, parallel selection supports interacting with many at once~\cite{wu2023point}. Desktop and mobile, 2D platforms, provide well-established techniques~\cite{jarvi2016one, wills1996selection}. For instance, on desktops, users can select files by holding the Ctrl or Shift buttons while clicking items, or by dragging the mouse to define a selection area. Here, pressing the Ctrl button supports serial selection, while the Shift button enables parallel grouping~\cite{jarvi2016one}. These are examples of quasi-modes, where users must maintain an action (e.g., holding a key or mouse button) throughout the process~\cite{lucas2005design, hinckley2006springboard, surale2017experimental, raskin2000humane}. It is efficient for contexts such as gaming and 3D editing tools that require rapid and fast multi-selection~\cite{kim2025pinchcatcher, xia2017collection}. In contrast, persistent modes are common in applications such as photo galleries, note editors, or email apps, where users toggle a dedicated mode that remains active until all desired items are grouped~\cite{ramanathan2016multi}. This type of multi-selection is particularly effective for selecting multiple, non-adjacent items, a task that typically involves target search. As each mode type has its own strengths and weaknesses, the optimal choice is dependent on the interaction context.

Virtual Reality (VR) environments support multi-selection using controllers~\cite{montano2020slicing, fernandez2022multi}. Wu et al. integrated point- and volume-based techniques for seamless serial and parallel selection~\cite{wu2023point}, while Li et al. used continuous sewing-like gestures for iterative serial selection~\cite{li2022designing}. MeTACAST proposed a context-aware multi-selection technique, where selection performance was enhanced by incorporating group-based context for spatial data interaction~\cite{zhao2023metacast}. However, controller-based interactions can be cumbersome and less flexible than dexterous hand gestures~\cite{juan2023immersive}.

Past work has explored multi-selection using microgestures to augment pinch~\cite{zhang2023multi, lee2016tunnelslice, li2024swarm}. Kim et al. introduced a two-handed method where pinches defined opposite corners of a square area cursor, selecting all targets within it~\cite{kim2018tpvr}. Shi et al. expanded this by testing finger pinches and wrist movements to control a cone-shaped area and switch between single- and multi-selection~\cite{shi2024experimental}. Also, researchers explored multi-finger techniques for selecting arbitrary regions of interest~\cite{zhang2023multi}. While these single-modality techniques reduce repetitive actions, they require learning new gestures different from the basic pinch gesture, which may limit practicality for general use in a Gaze+Pinch-based interaction context.

\subsection{Eye-Hand Interaction}
Gaze as an input device has a long tradition in HCI \cite{jacob1990you}, considering its speed \cite{sibert00}, naturalness and convenience \cite{jacob1991use}, and low physical effort \cite{wagner2023fitts,zhai1999manual}. To overcome the midas touch problem of eyes-only inputs \cite{jacob1990you}, interaction models have utilized multiple natural input combinations, including hand~\cite{lee2025Facilitating}, eyes~\cite{pfeuffer2017gazeP}, voice~\cite{lee2024gazepointar}, EEG~\cite{kim2023exploration}, and EMG~\cite{kaifosh2025generic}. Among these, Gaze+Pinch~\cite{pfeuffer2017gazeP} is common on commercial XR devices such as Meta Quest Pro and Apple Vision Pro, where users can aim with their eyes and manipulate content with a pinch gesture.

Researchers have highlighted the need to advance the Gaze+Pinch interaction model beyond its current limitations~\cite{pfeuffer2024design}. A key gap is the lack of built-in support for multi-target selection, an essential feature in many computing contexts. Recent approaches circumvent this limitation by moving remote content into a proximal `zoom-in' state displayed near the user, enabling area selection through direct pinching with two hands~\cite{liu2025reality, liu2025glance}. However, keeping UI elements at a distance is also essential for maintaining a clear overview, underscoring the need to extend the basic Gaze+Pinch model with more expressive features. The \textit{PinchCatcher} took a promising step in this direction~\cite{kim2025pinchcatcher}. PinchCatcher introduced a set of techniques for \textit{serial} selection while holding the quasi-mode, such as dwelling on the targets or using a hand movement gesture to add a target one by one. However, dwell time can be slow and prone to accidental activations~\cite{jacob1990you}, and extra hand movements may interfere with later manipulations. 

Recent work has defined microgestures based on ergonomic and scenario-dependent requirements~\cite{wolf2011taxonomy}, identified user-preferred microgestures performed with a single hand~\cite{chan2016user}, and enabled expressive thumb-to-finger microgestures to be recognized and used as input~\cite{soliman2018fingerinput}. In XR, microgestures have been applied to reduce fatigue in 3D selection~\cite{caillet20233d} and combined with gaze for map navigation~\cite{Danyluk24}, shortcuts~\cite{Taylor25}, scaling~\cite{mheen2026uniscale}, and multitasking~\cite{Wambecke21}. Our work builds on this foundation but differs by (1) focusing on parallel selection to rapidly select many targets, (2) leveraging multiple microgestures to avoid bimanual gestures and dwell time, and (3) examining basic gaze and hand motion for area definition.


\section{Interaction Design}
\subsection{Design Consideration}
We focus on quasi-modes over persistent modes and investigate their compatibility with the Gaze+Pinch framework~\cite{kim2025pinchcatcher, bashar2026eyes, zhu2023pinchlens}. Notably, persistent modes would also be possible, but current devices offer them through additional widgets, buttons, and menus. The general process of the investigated quasi-modes involves two steps~\cite{wu2023point, shi2023exploring}: (1) an activation gesture while gazing at the first anchor, and (2) a confirmation gesture for the second anchor to define the area. Figure~\ref{fig:tech} and \ref{fig:area} illustrate the steps for each technique. Our prototype supports these steps through visual feedback: the targets turn yellow when they are looked/pointed at and green once they are grouped. In addition, sphere indicators are placed on the index, thumb, and middle fingertips depending on the technique, indicating current gesture engagement (Figure~\ref{fig:trailInfo}).

A common method for area selection relies on manual input using a physical controller~\cite{wu2023point, li2022designing}. Typically, a user presses a trigger button to activate area selection, moves the controller to define the desired region, and releases the trigger to confirm~\cite{wu2023point}. This ``drag-to-define'' mechanism has also been adapted for controller-free contexts using alternative activation methods~\cite{shi2023exploring, liu2025reality}. Still, a standard area selection for the Gaze+Pinch paradigm has not yet been established. Therefore, to evaluate our proposed technique, we employ a conventional hand-driven area-selection modality as a baseline (Figure~\ref{fig:area}, left) and compare its performance with our gaze-driven approach. We selected this hand-based method as a baseline, as it represents the standard ray-casting and ``drag-to-define'' mechanics most widely deployed in current XR and 2D systems. Empirical comparisons against serial selection (adding items sequentially) or bimanual bounding boxes (e.g., using two hands to frame an area~\cite{kim2018tpvr, liu2025reality}) were omitted. We view these as complementary techniques addressing different spatial and operational demands; our goal is to isolate and evaluate the motor and cognitive performance of one-handed microgesture quasi-modes and area selection modalities within the default Gaze+Pinch framework.


To seamlessly integrate parallel multi-selection into the conventional Gaze+Pinch framework without disrupting its continuous workflow, resolving input overlap is a primary design challenge. In Gaze+Pinch, the index-thumb pinch already selects the gazed target, and pinch-and-drag translates it~\cite{pfeuffer2017gazeP, pfeuffer2024design}. Prior controller-free methods often initiate area selection with index-thumb pinch~\cite{shi2023exploring, shi2024experimental}, but since our goal covers both the mode switch and the subsequent translation, reusing it would make pinch-and-drag ambiguous between moving targets and drawing an area. We instead included middle-pinch as its closest conflict-free counterpart, which keeps the same press-drag-release mechanics while leaving the index pinch for manipulation. Furthermore, while gesture-based serial selection works well for small sets, its motor cost scales linearly with target density, quickly inducing fatigue.

Thus, we decoupled our parallel selection mechanics from both bimanual framing and standard pinch triggers. Instead, we explored three one-handed microgestures as distinct quasi-modes, allowing users to rapidly define spatial bounding areas with minimal motor effort while preserving the default pinch gesture exclusively for subsequent object manipulations.

\subsection{Quasi-mode-switching Methods}
The first mode-switching technique, \textbf{semi-pinch}, allows users to gaze at a target and perform a semi-pinch to activate the area cursor. A full pinch confirms the selection, while reopening the pinch cancels it if the wrong target was activated. This method integrates smoothly with standard Gaze+Pinch actions, as performing a pinch or a full release from a semi-pinch is easier. In case of errors, the user can reactivate the area cursor on the correct target. We defined three pinch states using the distance ($d$) between the index finger and thumb, based on prior work~\cite{kim2025pinchcatcher, zhu2023pinchlens}. The full pinch ($d < 2\,\mathrm{cm}$) occurs when the fingertips touch, indicated by a green sphere on the index fingertip, enabling indirect interaction with the gazed targets. The semi-pinch ($2\,\mathrm{cm} \leq d \leq 7\,\mathrm{cm}$), shown in yellow, activates the multi-selection mode. The full-release pinch ($d > 10\,\mathrm{cm}$), indicated in red, terminates the grouping of all targets. The index pinch-based functions, pinch and full-release, were active only when the semi-pinch gesture was enabled.

The second, \textbf{middle-pinch}, based on prior work~\cite{shi2024experimental, arslan2024tinkerxr}, can be considered analogous to pressing the middle mouse button. Here, the middle finger is used to activate the area cursor on the gazed target, with a pinch release gesture confirming the grouping. The area cursor was active when the distance between the thumb and middle fingertip was below a 2 cm threshold. This method has demonstrated effective mode-switching performance in previous work, allowing for quicker transitions between the default and multi-selection modes~\cite{surale2019experimental}.

Lastly, \textbf{Micro-tap}, a thumb-based tap gesture, aligns well with the confirmation semantics of a pinch gesture~\cite{kin2024stmg, kim2025t2iray}. Users can tap down to activate the area cursor when gazing at a target, and tap release to finalize the grouping. We used the Shape Recognition feature of the Meta SDK to detect the fist gesture and when the thumb is extended. The tap event is determined based on the distance between the thumb tip and index proximal phalanx: a tap is registered when the distance falls below 3 cm, and a tap release is recognized when the distance exceeds 4 cm after a tap has been initiated. This method involves switching between two distinct gestures based on function, allowing clear separation and reduced ambiguity.

\subsection{Area Selection Modalities}
\begin{figure}
  \includegraphics[width=0.975\linewidth]{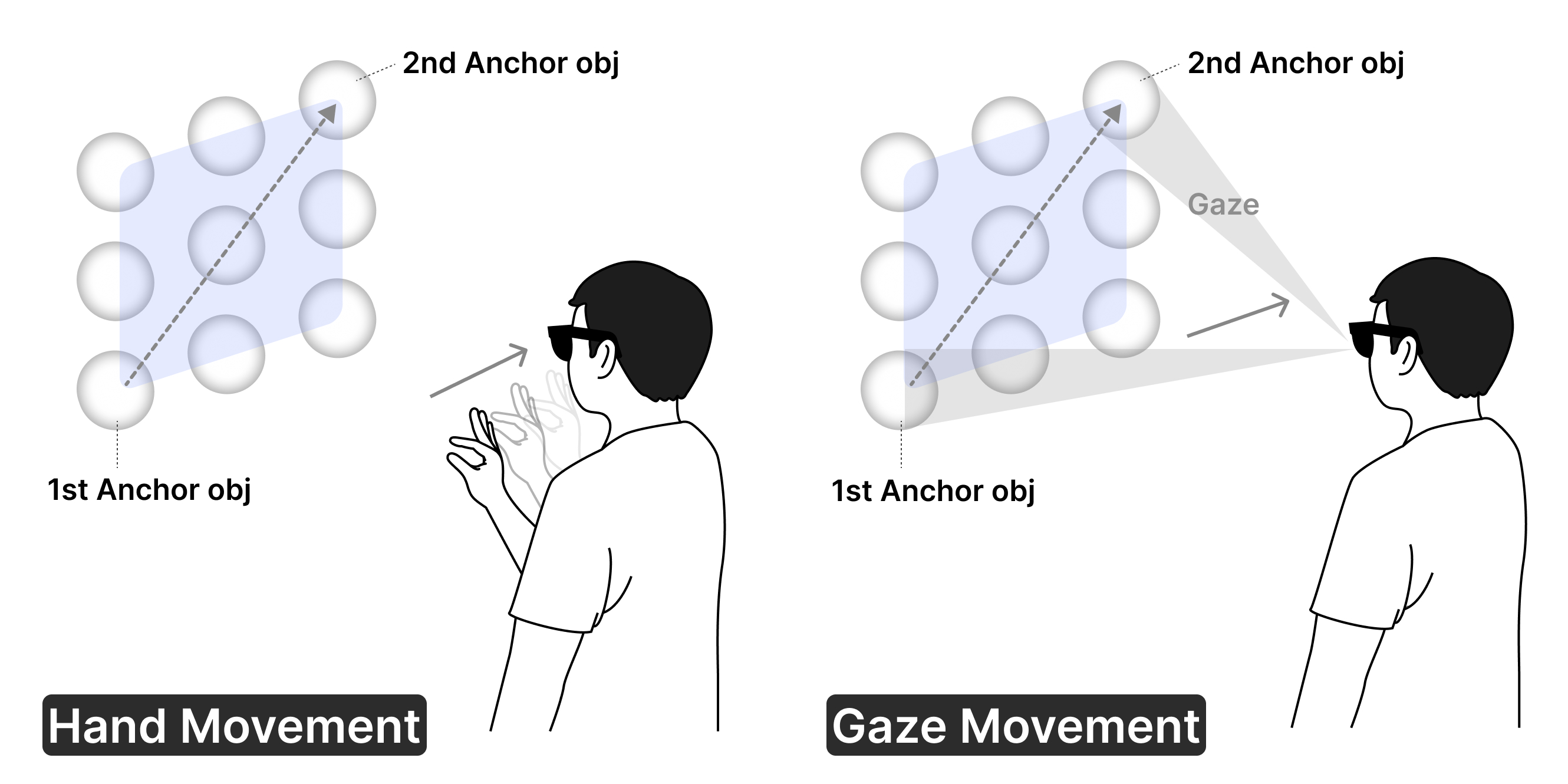}
  \caption{Hand- (left) and gaze-driven (right) area selection modalities: Both fix the first vertex of the selection area upon performing the multi-selection activation gesture. Users then define the opposite diagonal vertex, either by moving their hand or shifting their gaze, expanding the area cursor to include all desired targets.}
  \label{fig:area}
\end{figure}

After entering the quasi-mode, users specify the selection area using one of two continuous pointing modalities (hand vs. gaze) (Figure~\ref{fig:area}). In both methods, the first anchor is fixed to the initial target. In the \textbf{hand-driven} method, commonly used in XR applications~\cite{shi2023exploring, shi2024experimental, wu2023point}, the opposite vertex of the area cursor moves with the displacement of the user's hand, so that the area expands or shrinks as the hand moves (Figure~\ref{fig:area}-left). We applied the velocity-based scaling algorithm to support smooth and efficient interaction~\cite{wilkes2008advantages}. In the \textbf{gaze-driven} method, the opposite vertex follows the target hit by the filtered gaze ray (Figure~\ref{fig:area}-right)~\cite{shi2023exploring}. Visual feedback in the form of a smoothed cursor helps users track their gaze landing position.

\subsection{Grouped Object Manipulation}
After grouping the target objects, users can manipulate them. For example, a dragging operation is a basic demonstration of extending Gaze+Pinch to multiple targets with the same velocity-based mapping algorithm used for area definition~\cite{wilkes2008advantages}. In principle, users could also execute functions such as duplicating, deleting, adjusting options (e.g., Internet of Things (IoT) lighting, data visualization), or text editing, similar to operations on desktop or mobile platforms~\cite{pfeuffer2023palmgazer, israr2024stereohaptics, schenkluhn2024connecting}. As well, objects can be ungrouped by releasing the pinch or by selecting new targets.


\section{Evaluation}
\subsection{Study Design}
\subsubsection{Task}
\begin{figure*}
  \includegraphics[width=\textwidth]{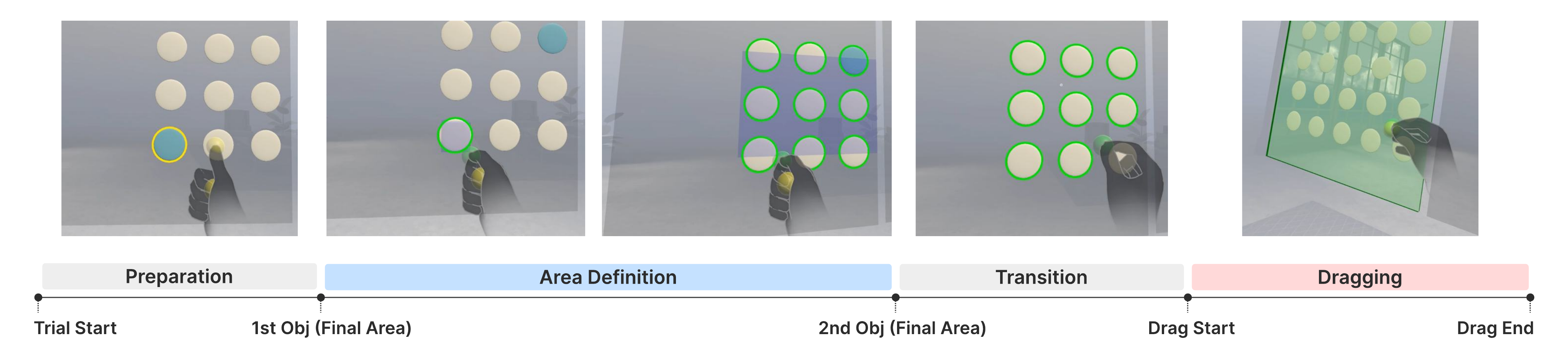}
  \centering
  \caption{Each study trial consisted of four phases: (1) Preparation, including visual search and any re-trial if an error occurred. (2) Area definition, where participants selected the first anchor and defined the area using the assigned technique, confirming it on the second anchor. (3) Transition, the interval between confirmation and the start of dragging, representing the shift from multi-selection to pinch interaction. (4) Dragging, in which participants completed the trial by dragging the grouped targets to the nearby window.}
  \label{fig:trailInfo}
\end{figure*}

We designed the multiple target grouping task based on the previous multi-selection studies for evaluation~\cite{wu2023point, kim2025pinchcatcher, jeong2025understanding}. Participants were instructed to group all circular targets presented on a 2D window using the assigned technique. The center of the 2D window was positioned 1.5 m away from the participant’s head, and each target subtended 6\textdegree. In the 5×5 layout, the grid spanned 40\textdegree~per side, which was the largest size that did not require excessive head movement to view targets at the vertices (Figure~\ref{fig:trailInfo}).

We restricted our evaluation to a 2D use case to eliminate confounding variables and focus strictly on area-generation performance. Since 3D environments introduce occlusions that often require excessive head movements and prolonged search times, we implemented a 2D UI layout in which targets are confined within the user’s field of view (FoV). This design aligns with established window-based interfaces prevalent across AR glasses and XR HMDs~\cite{arora2025positioning}. Additionally, we designed the task without distractors to separate the visual search component from interaction and focus solely on area-generation performance.

We designed three square grid layouts to examine performance across different selection area sizes. The 3×3 (20\textdegree~per side) and 4×4 (30\textdegree~per side) layouts were positioned within the bounds of the 5×5 layout. Each task employed diagonal area selection~\cite{shi2023exploring, jeong2025understanding} with the predefined first and second anchor targets (highlighted in blue). The first anchor was placed at one vertex of the square layout, and the second at the diagonally opposite vertex, enabling participants to select all targets with a single use of the parallel multi-selection technique. As the diagonal distance between the anchors increased with layout size, area definition resembled a Fitts' law pointing task with constant target width and varying amplitude~\cite{wagner2023fitts, hansen2018fitts}. After grouping all targets, participants performed a dragging interaction to investigate the compatibility of the multi-selection technique with the basic Gaze+Pinch interaction model~\cite{pfeuffer2017gazeP, pfeuffer2024design}. This transition reflects practical workflows, as users typically perform subsequent actions immediately after completing a multi-selection.


\subsubsection{Experimental Setup and Implementation}
The study was implemented with Unity (2022.3.60f1) and Meta XR-all-in-One SDK (v76) on a Meta Quest Pro (90 Hz, Visible FoV: 106° (horizontal), 95.57° (diagonal)) using its embedded eye-tracker (30 Hz). We applied a 1\texteuro~filter to gaze and hand movement to reduce noise and smooth the tracking input~\cite{casiez20121, Zhang22}. The parameters were set to $f_{c_{min}}$=0.9 and $\beta$=15 for gaze and $f_{c_{min}}$=~0.9 and $\beta$=~90 for hand movement, as in the previous Gaze+Pinch-based studies~\cite{wagner2024eye}. The collider size of the target was set to 1.4 times larger than the visualized size, to account for low gaze tracking accuracy~\cite{hou2024unveiling, sipatchin2020accuracy, stein2021comparison}. We applied the velocity-based scaling algorithm proposed in~\cite{wilkes2008advantages} for indirect hand input over distance. The source code is publicly available\footnote{\url{https://github.com/jinwook31/Gaze-and-Pinch-Multiselection}}.

\subsubsection{Procedure}
After filling out the consent and demographics form, participants were briefed on the task and each parallel multi-selection technique. Then, they wore the HMD and completed the eye-tracking calibration provided by Meta, followed by a brief test to verify their gaze-targeting accuracy. The participants tried out the multi-selection techniques and subsequent dragging before starting the main experiment. Two training trials for each technique were provided to help users get accustomed to the current condition. Each technique was tested across three layout blocks, and their order was randomized.

Each trial comprised four phases (Figure~\ref{fig:trailInfo}). In the preparation phase, participants centered the gaze cursor, after which the system displayed a layout with its target configuration. In the area-definition phase, participants grouped targets by selecting the first and second anchors, highlighted in blue. The transition phase followed, where they switched from the assigned multi-selection method to a pinch gesture to initiate dragging. In the placement phase, participants moved the grouped targets into the side window, which turned green upon successful placement. The side window’s position depended on the second anchor: if it was on the right side of the center window, the side window appeared on the right to minimize the dragging distance.

Participants were instructed to perform the task quickly and accurately. After three blocks, they rated each method’s usability and could take breaks. At the end of the study, they ranked the techniques and reflected on their overall experience in a short interview. The experiment included 3 techniques x 2 area selection modalities x 3 layouts x 12 repetitions (including 2 training trials) = 216 trials per participant. The overall experiment took 50 minutes.

\subsection{Evaluation Metrics}
As shown in Figure~\ref{fig:trailInfo}, the preparation phase began with gaze at the center window and lasted until the first anchor was fixated to activate the area cursor. Error cases in this phase included incorrect area activations that had to be cancelled and retried with a pinch release, as well as unsuccessful attempts to confirm grouping properly. Based on the area cursor used for grouping, we then segmented the data into the subsequent phases to enable a precise examination of the contributing factors in each phase. Error behavior was quantified by recording trials without using defined anchors properly and the number of missing targets in the final group.

We assessed a combination of quantitative and qualitative metrics to comprehensively evaluate the techniques. First, we measured the completion time for the overall task as well as for each distinct phase, which included preparation, area definition, transition, and dragging. We also quantified the dominant hand (DH) movement during each phase by calculating the elapsed palm translation value. As an error metric, we recorded false area activations. It was defined as any area activation triggered during the preparation phase that was not used for the final grouping, as it required participants to manually correct incorrectly anchored targets. For the subjective evaluation, we gathered user feedback utilizing a 7-point Likert scale across the System Usability Scale (SUS)~\cite{brooke2013sus}, the NASA Task Load Index (NASA-TLX)~\cite{hart2006nasa}, and a single-item satisfaction measure~\cite{yu2020fully}. At the conclusion of the experiment, participants ranked the six interaction techniques and engaged in brief, open-ended interviews to discuss their overall experience and the rationale behind their specific rankings.

\subsection{Participants}
We recruited 30 participants (M = 26.3 years, SD = 4.15; 15 males, 15 females) from a local university. All were right-handed; 10 wore glasses, 5 wore contact lenses, and 10 had other vision corrections. Prior experience, rated from 0 (none) to 5 (expert), was 3.17 (SD = 1.44) for VR, 2.86 (SD = 1.06) for VR controllers, 2.69 (SD = 1.34) for hand interaction, and 1.86 (SD = 1.33) for gaze interaction. The study was approved by the KAIST Institutional Review Board (IRB, KH2022-037), and each participant received 10 USD in compensation.


\section{Results}
Our evaluation included 5400 parallel multi-selection trials, excluding the training trials. Additionally, we excluded trials with excessive completion time over 15~s (Total=131, M=4.37, SD=3.54), without a defined anchor (Total=81, M=2.70, SD=3.22), and with missing targets in the final group (Total=132, M=4.40, SD=2.82). We excluded these trials to prevent outliers and procedural errors. These trials were not repeated to avoid fatigue and ensure consistency. Among 344 excluded trials, 31.87\% were from micro-tap, 30.97\% from middle-pinch, and 30.89\% from semi-pinch. Exclusions were spread across participants (3--25 per participant, M = 11.47, SD = 6.17). We analyzed a total of 5056 trials (93.63\%).

\begin{figure*}
  \includegraphics[width=0.9\textwidth]{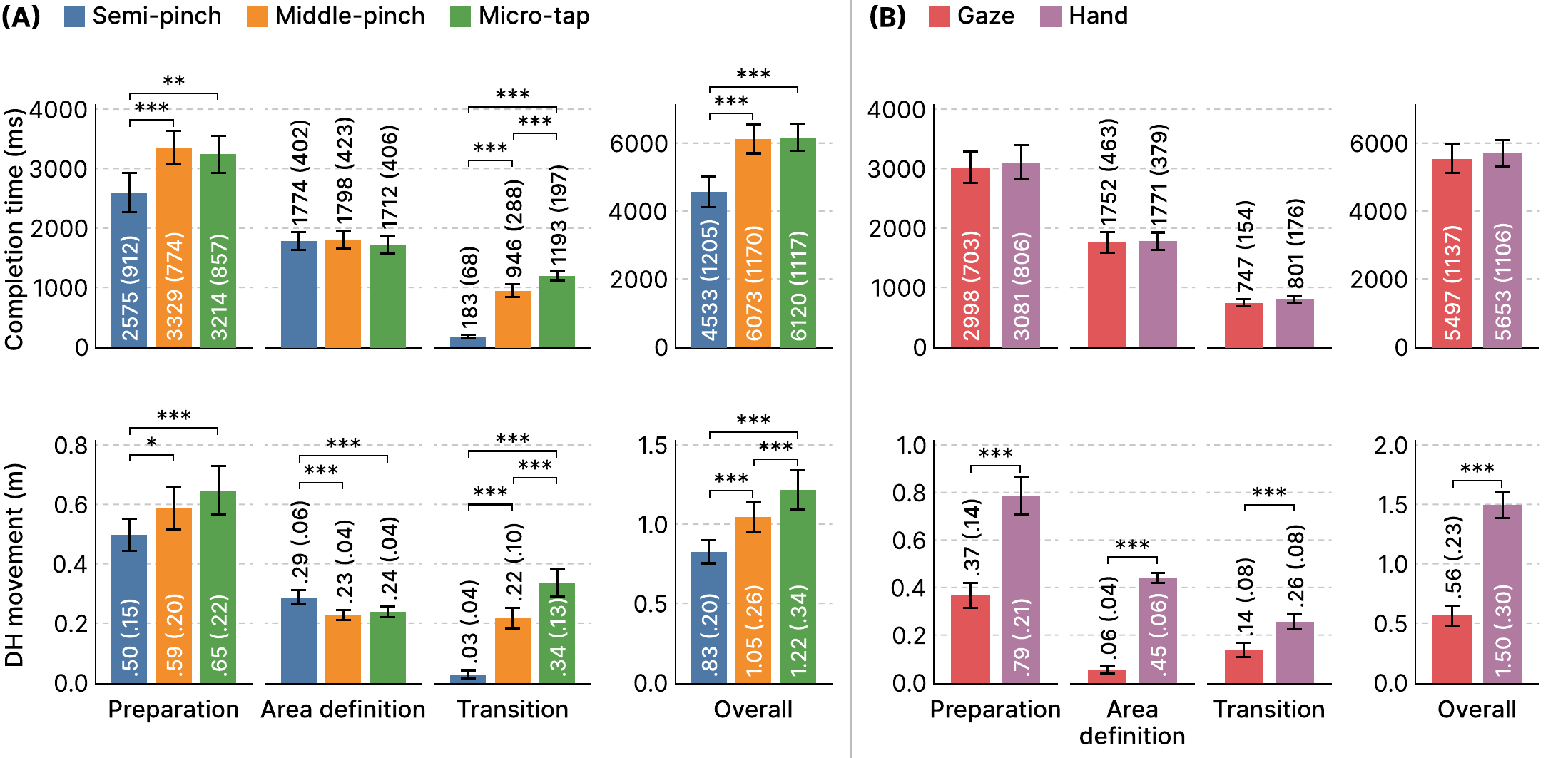}
  \centering
  \caption{Average completion time and DH movement across phases, showing the main effects of (A) multi-selection gesture and (B) area selection modality. Error bars represent 95\% confidence intervals (CI). Statistical significance is represented by * for p$<$.05, ** for p$<$.01, and *** for p$<$.001.}
  \label{fig:mainEffect}
\end{figure*}

After confirming the assumption of normality with Shapiro-Wilk's test (p$>$.05), we conducted a three-way repeated-measures ANOVA with three multi-selection gestures, two area selection modalities, and three layout sizes as within-subject factors (Figure~\ref{fig:mainEffect}). As each measure was analyzed in four phase-level ANOVAs, effects were additionally evaluated with Bonferroni correction. Significant effects were followed by Bonferroni-corrected post-hoc pairwise comparisons, and all significant comparisons are listed in the supplementary material. We analyzed the questionnaire data using the Friedman test and conducted post-hoc analyses with the Wilcoxon Signed-Rank test.

\subsection{Phase: Preparation}
\subsubsection{Completion Time}
There was a significant main effect of the multi-selection gesture ($F_{c}$(2.00, 57.96)=12.13, p$<$.001, $\eta_{p}^{2}$=.30). Post-hoc tests showed that micro-tap (M=3214.28, SD=857.4) and middle-pinch (M=3329.39, SD=774.4) took more time (t(29)s$>$3.87, ps$<$.002) for area activation than semi-pinch (M=2575.49, SD=912.3), with no difference between each other (t(29)=0.71, p=1). There was also a significant main effect of layout size ($F_{c}$(1.94, 56.21)=11.57, p$<$.001, $\eta_{p}^{2}$=.29) that 5x5 (M=3298.29, SD=763.9) required more time (t(29)s$>$2.74, ps$<$.031) than 3x3 (M=2803.27, SD=753.0) and 4x4 (M=3017.60, SD=721.3), with no difference between 3x3 and 4x4 (t(29)=1.93, p=.192). The main effect of the area selection modality was not significant ($F_{c}$(1, 29)=.43, p=.519, $\eta_{p}^{2}$=.01).

There was a significant interaction between area selection modality and layout size ($F_{c}$(1.59, 46.18)=7.81, p=.002, $\eta_{p}^{2}$=.21). Post-hoc comparisons revealed that with the hand-based modality, the 3x3 took shorter than 5x5 ($\Delta$=754.15, t(29)=-4.90, p$<$.001), and the 4x4 took shorter than 5x5 ($\Delta$=583.67, t(29)=-4.40, p$<$.001); no differences were significant between layout sizes with the gaze-based modality.

\subsubsection{DH Movement}
There was a main effect of the multi-selection gesture ($F_{c}$(1.96, 56.88)=9.86, p$<$.001, $\eta_{p}^{2}$=.25). From post-hoc comparisons, semi-pinch (M=.50, SD=.15) required significantly less hand movement (t(29)s$>$2.77, ps$<$.029) for preparation than middle-pinch (M=.59, SD=.20) and micro-tap (M=.65, SD=.22), with no difference between middle-pinch and micro-tap (t(29)=1.77, p=.261). For the main effect of area selection modality ($F_{c}$(1, 29)=209.53, p$<$.001, $\eta_{p}^{2}$=.88), the hand-based modality (M=.79, SD=.21) required more hand movement for preparation than the gaze-based modality (M=.37, SD=.14). Lastly, there was also a main effect of layout size ($F_{c}$(1.53, 44.24)=60.25, p$<$.001, $\eta_{p}^{2}$=.68) showing more DH movement (t(29)s$>$5.85, ps$<$.001) as the layout size gets larger (3x3 (M=.49, SD=.15) $<$ 4x4 (M=.57, SD=.17) $<$ 5x5 (M=.68, SD=.20)).

The interaction between area selection modality and layout size was also significant ($F_{c}$(1.76, 50.90)=36.13, p$<$.001, $\eta_{p}^{2}$=.55). Post-hoc comparisons revealed that within the gaze-based modality, 3x3 was less than 4x4 ($\Delta$=.04, t(29)=-3.65, p=.003) and 5x5 ($\Delta$=.05, t(29)=-3.05, p=.015). Within the hand-based modality, 3x3 was less than 4x4 ($\Delta$=.13, t(29)=-5.40, p$<$.001) and 5x5 ($\Delta$=.34, t(29)=-9.08, p$<$.001); 4x4 was less than 5x5 ($\Delta$=.21, t(29)=-6.00, p$<$.001).


\subsection{Phase: Area Definition}
\subsubsection{Completion Time}
There was only a main effect of layout size ($F_{c}$(1.78, 51.76)=27.94, p$<$.001, $\eta_{p}^{2}$=.49), indicating that participants significantly spent more time defining area (t(29)s$>$3.35, ps$<$.007) as the layout size increased (3x3 (M=1579.92, SD=307.0) $<$ 4x4 (M=1790.98, SD=424.2) $<$ 5x5 (M=1913.22, SD=422.1)). There was no main effect of multi-selection gesture ($F_{c}$(1.86, 53.83)=1.03, p=.359, $\eta_{p}^{2}$=.03) or area selection modality ($F_{c}$(1, 29)=.06, p=.814, $\eta_{p}^{2}$=.002).

\subsubsection{DH Movement}
There was a significant main effect of multi-selection gesture ($F_{c}$(1.71, 49.71)=25.83, p$<$.001, $\eta_{p}^{2}$=.47). Post-hoc comparison showed that semi-pinch (M=.29, SD=.06) had significantly larger hand movement (t(29)s$>$5.46, ps$<$.001) than middle-pinch (M=.23, SD=.04) and micro-tap (M=.24, SD=.04), whereas no difference was observed between the middle-pinch and the micro-tap (t(29)=.48, p=1). There was a main effect of area selection modality ($F_{c}$(1, 29)=1699.42, p$<$.001, $\eta_{p}^{2}$=.98) indicating that the hand-based modality (M=.45, SD=.06) required more hand movement than the gaze-based modality (M=.06, SD=.04). Lastly, the main effect of layout size ($F_{c}$(1.89, 54.93)=119.69, p$<$.001, $\eta_{p}^{2}$=.80) showed significantly more hand movement (t(29)s$>$5.83, ps$<$.001) as the layout size increased (3x3 (M=.20, SD=.04) $<$ 4x4 (M=.26, SD=.05) $<$ 5x5 (M=.30, SD=.05)).

Additionally, there was an interaction effect between the layout size and area selection modality ($F_{c}$(1.97, 57.12)=169.41, p$<$.001, $\eta_{p}^{2}$=.85). Post-hoc comparisons showed that within the hand-based modality, 3x3 was less than both 4x4 ($\Delta$=.12, t(29)=-9.99, p$<$.001) and 5x5 ($\Delta$=.22, t(29)=-20.55, p$<$.001), and 4x4 was less than 5x5 ($\Delta$=.10, t(29)=-7.95, p$<$.001); no differences reached significance between layout size within the gaze-based modality.

\subsection{Phase: Transition}
\subsubsection{Completion Time}
There was a significant main effect of multi-selection gesture ($F_{c}$(1.49, 43.25)=270.18, p$<$.001, $\eta_{p}^{2}$=.90). The transition time differed significantly (t(29)s$>$6.53, ps$<$.001) across all techniques (Micro-tap (M=1193.44, SD=197.1) $>$ Middle-pinch (M=945.96, SD=288.2) $>$ Semi-pinch (M=183.29, SD=67.9)). Also, the main effect of layout size ($F_{c}$(1.95, 56.54)=4.97, p=.011, $\eta_{p}^{2}$=.15), showed only transition on 5x5 (M=815.61, SD=181.5) condition significantly took longer (t(29)=3.03, p=.015) than 3x3 (M=751.62, SD=128.1), but not with 4x4 (M=755.46, SD=176.6). However, there was no main effect of area selection modality ($F_{c}(1, 29)$=3.77, p=.062, $\eta_{p}^{2}$=.12).

There was a significant interaction between area selection modality and multi-selection gesture ($F_{c}$(1.76, 51.06)=5.82, p=.007, $\eta_{p}^{2}$=.17). Post-hoc comparisons revealed that for middle-pinch, the hand-based modality required longer transition time to pinch than the gaze-based modality ($\Delta$=174.63, t(29)=3.42, p=.006), whereas no difference between modalities was observed for the other gestures.

\subsubsection{DH Movement}
There was a significant main effect of multi-selection gesture ($F_{c}$(1.74, 50.54)=124.16, p$<$.001, $\eta_{p}^{2}$=.81). Post-hoc test showed the DH movement for transition was significantly different (t(29)s$>$7.00, ps$<$.001) between each technique (Micro-tap (M=.34, SD=.13) $>$ Middle-pinch (M=.22, SD=.10) $>$ Semi-pinch (M=.03, SD=.04)). There was also a main effect of area selection modality ($F_{c}$(1, 29)=86.24, p$<$.001, $\eta_{p}^{2}$=.75) indicating that the hand-based modality (M=.26, SD=.08) moved the DH more than the gaze-based modality (M=.14, SD=.08). The main effect of layout size ($F_{c}$(1.95, 56.42)=11.82, p$<$.001, $\eta_{p}^{2}$=.29) showed that DH significantly moved more in 5x5 (M=.23, SD=.09) than 3x3 (M=.17, SD=.08) and 4x4 (M=.19, SD=.07) (t(29)s$>$2.85, ps$<$.024), but not between 3x3 and 4x4 (t(29)=1.87, p=.214).

There was an interaction effect of area selection modality with multi-selection gesture ($F_{c}$(1.70, 49.24)=48.35, p$<$.001, $\eta_{p}^{2}$=.63). Post-hoc comparisons revealed that with micro-tap, the hand-based modality caused greater DH movement than the gaze-based modality ($\Delta$=.14, t(29)=6.10, p$<$.001), and with middle-pinch as well ($\Delta$=.20, t(29)=12.43, p$<$.001), whereas the two modalities did not differ with semi-pinch.


\subsection{Overall Task} 
\subsubsection{Completion Time}
For the main effect of multi-selection gesture ($F_{c}$(1.95, 56.48)=46.14, p$<$.001, $\eta_{p}^{2}$=.61), the post-hoc test revealed that the semi-pinch (M=4533.05, SD=1205.2) enabled faster multi-selection than either middle-pinch (M=6073.17, SD=1170.4) or micro-tap (M=6119.74, SD=1117.2) (t(29)s$>$7.99, ps$<$.001). However, there was no significant difference between the middle-pinch and the micro-tap based technique (t(29)=.24, p=1). There was also a main effect of layout size ($F_{c}$(1.96, 56.91)=24.77, p$<$.001, $\eta_{p}^{2}$=.46) that overall multi-selection time increased as layout size grew (3x3 (M=5134.80, SD=1015.9) $<$ 4x4 (M=5564.04, SD=1086.1) $<$ 5x5 (M=6027.12, SD=1131.7)) (t(29)s$>$3.20, ps$<$.010). However, there was no main effect of area selection modality ($F_{c}$(1, 29)=.72, p=.404, $\eta_{p}^{2}$=.02).

There was only a significant interaction effect between area selection modality and layout size ($F_{c}$(1.70, 49.25)=9.10, p$<$.001, $\eta_{p}^{2}$=.24). At a 5x5, the hand-based modality produced longer completion time than the gaze-based modality ($\Delta$=674.36, t(29)=3.37, p=.006). However, no differences were significant between the area selection modalities within the 3x3 and 4x4.

\subsubsection{DH Movement}
A main effect of multi-selection gesture ($F_{c}$(1.90, 55.23)=55.69, p$<$.001, $\eta_{p}^{2}$=.66) showed that the micro-tap (M=1.22, SD=.34) significantly required the most movement for multi-selection and followed by middle-pinch (M=1.05, SD=.26), and semi-pinch (M=.83, SD=.20) (t(29)s$>$4.56, ps$<$.001). Also, the main effect of area selection modality ($F_{c}$(1, 29)=583.73, p$<$.001, $\eta_{p}^{2}$=.95) showed that hand-based modality (M=1.50, SD=.30) significantly required more DH movement during interaction than the gaze-based modality (M=.56, SD=.23). Lastly, for the main effect of layout size ($F_{c}$(1.76, 51.02)=120.03, p$<$.001, $\eta_{p}^{2}$=.81), significantly more DH movement was required as the layout got larger (3x3 (M=.86, SD=.23) $<$ 4x4 (M=1.03, SD=.25) $<$ 5x5 (M=1.21, SD=.28)) (t(29)s$>$8.00, ps$<$.001).

There was a significant interaction between area selection modality and gesture ($F_{c}$(1.95, 56.42)=12.95, p$<$.001, $\eta_{p}^{2}$=.31). Post-hoc comparisons revealed that within the gaze-based modality, micro-tap was higher than middle-pinch ($\Delta$=.20, t(29)=6.70, p$<$.001) and semi-pinch ($\Delta$=.27, t(29)=7.13, p$<$.001), but not between middle-pinch and semi-pinch. Within the hand-based modality, micro-tap was higher than semi-pinch ($\Delta$=.52, t(29)=7.99, p$<$.001), and middle-pinch was higher than semi-pinch ($\Delta$=.37, t(29)=6.84, p$<$.001), but not between middle-pinch and micro-tap.

There was also a significant interaction between area selection modality and layout size ($F_{c}$(1.74, 50.58)=103.19, p$<$.001, $\eta_{p}^{2}$=.78). Post-hoc comparisons revealed that within the gaze-based modality, 3x3 showed less movement than at 4x4 ($\Delta$=.06, t(29)=-2.86, p=.024) and 5x5 ($\Delta$=.07, t(29)=-2.98, p=.017), but not between 4x4 and 5x5. Within the hand-based modality, movement at 3x3 was lower than at 4x4 ($\Delta$=.28, t(29)=-9.81, p$<$.001) and 5x5 ($\Delta$=.64, t(29)=-14.62, p$<$.001); 4x4 was also lower than at 5x5 ($\Delta$=.36, t(29)=-9.05, p$<$.001).

\begin{figure}
  \includegraphics[width=0.85\linewidth]{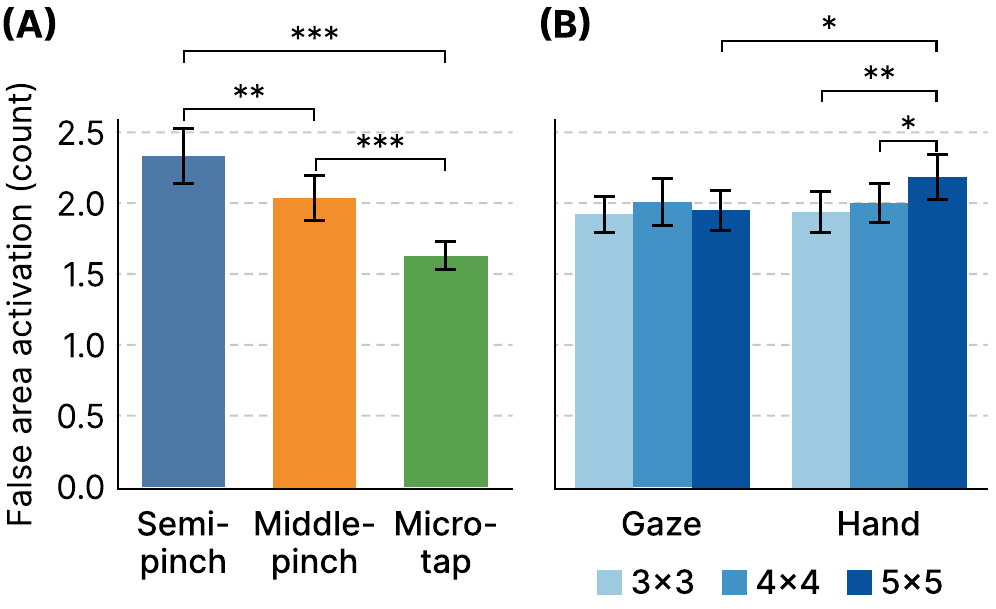}
  \centering
  \caption{False area activations, including the main effect of (A) multi-selection gesture and (B) the interaction effect between the area selection modality and layout size. Error bars represent 95\% CI. Statistical significance is represented by * for p$<$.05, ** for p$<$.01, and *** for p$<$.001.}
  \label{fig:Err}
\end{figure}


\subsection{False Area Activation}
There was a significant main effect of the multi-selection gesture on false area activation (Figure~\ref{fig:Err}; $F_{c}$(1.96, 56.75)=30.37, p$<$.001, $\eta_{p}^{2}$=.51), indicating significant differences between all pairs (t(29)s$>$3.24, ps$<$.009). The semi-pinch (M=2.34, SD=.52) caused most false area activation, followed by middle-pinch (M=2.04, SD=.42) and micro-tap (M=1.64, SD=.26). There was also a main effect of layout size ($F_{c}$(1.91, 55.49)=3.71, p=.032, $\eta_{p}^{2}$=.11). The post-hoc result shows that there was only a significant difference (t(29)=2.88, p=.022) between 3x3 (M=1.94, SD=.33) and 5x5 (M=2.07, SD=.35), but not with 4x4 (M=2.01, SD=.35). There was no main effect of area selection modality ($F_{c}$(1, 29)=1.98, p=.170, $\eta_{p}^{2}=.06$).

The interaction between area selection modality and layout size ($F_{c}$(1.99, 57.69)=6.74, p=.002, $\eta_{p}^{2}$=.19) showed: Within the hand-based modality, false area activation at 3x3 was lower than at 5x5 ($\Delta$=.25, t(29)=-3.88, p=.002) and at 4x4 was lower than at 5x5 ($\Delta$=.18, t(29)=-3.17, p=.011); no layout differences were significant within the gaze-based modality. At 5x5, the hand-based modality caused more false area activations than the gaze-based modality ($\Delta$=.23, t(29)=3.17, p=.012).

In addition, the three-way interaction was significant ($F_{c}$(3.55, 103.03)=2.68, p=.042, $\eta_{p}^{2}$=.08). For the semi-pinch at the 3x3 layout, the hand-based modality triggered higher false area activation than the gaze-based modality ($\Delta$=.37, t(29)=3.64, p=.003). Within the hand-based modality for the middle-pinch, the false area activation was lower in 3x3 than in 5x5 ($\Delta$=.31, t(29)=-2.55, p=.049). Within the gaze-based modality for the semi-pinch, 3x3 was lower than both 4x4 ($\Delta$=.42, t(29)=-5.45, p$<$.001) and 5x5 ($\Delta$=.34, t(29)=-4.64, p$<$.001) layout.


\subsection{Questionnaire}
\begin{figure*}
  \includegraphics[width=0.9\textwidth]{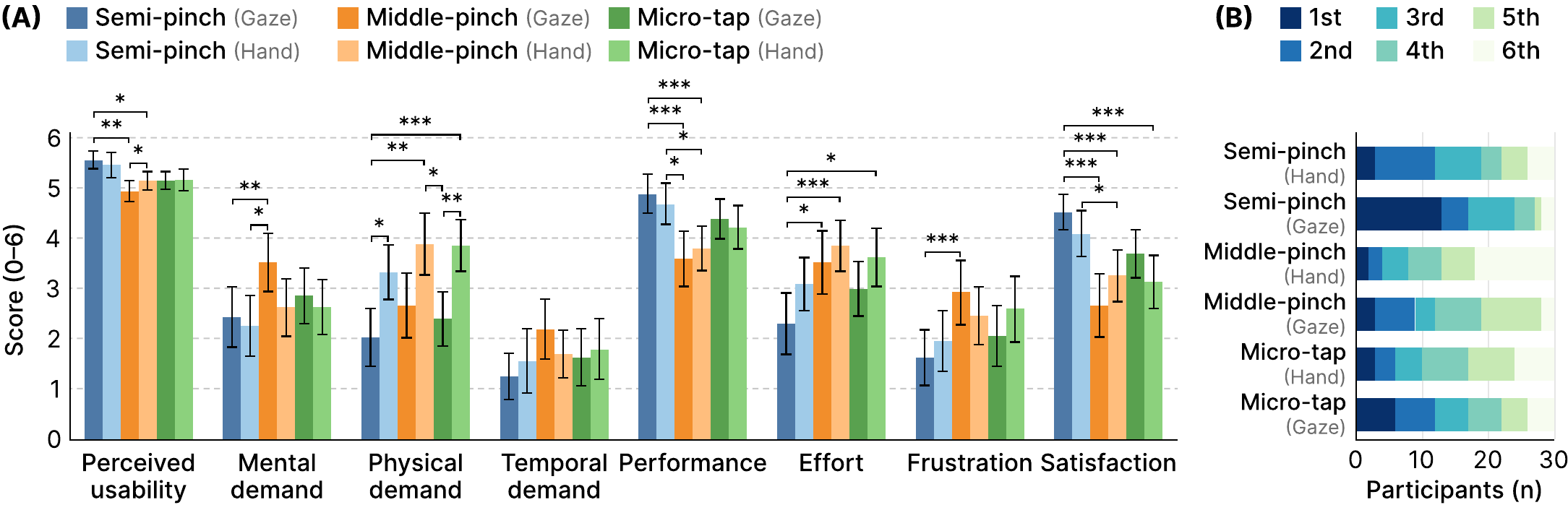}
  \centering
  \caption{Results of subjective evaluation and preference for the designed parallel multi-selection techniques. (A) Average scores for SUS, NASA-TLX, and a single-item satisfaction questionnaire on a 7-point Likert scale (0–6). Error bars indicate 95\% CI. Statistical significance is denoted as *p $<$ .05, **p $<$ .01, and ***p $<$ .001. (B) Participants’ rankings of each multi-selection gesture and area selection modality combination.}
  \label{fig:QandRank}
\end{figure*}

The analysis revealed significant main effects of multi-selection techniques for several NASA-TLX dimensions~\cite{hart2006nasa} (Figure~\ref{fig:QandRank} (A)): Mental Demand ($\chi^2(5)$=19.05, p=.002), Physical Demand ($\chi^2(5)$=33.17, p$<$.001), Performance ($\chi^2(5)$=30.55, p$<$.001), Effort ($\chi^2(5)$=27.92, p$<$.001), and Frustration ($\chi^2(5)$=21.25, p$<$.001). There was also a main effect of Satisfaction ($\chi^2(5)$=27.23, p$<$.001). Post-hoc comparisons consistently showed that semi-pinch–based techniques were rated more positively than middle-pinch-based techniques (Figure~\ref{fig:QandRank} (A)). In terms of perceived usability, all techniques scored above 4.05, which is the minimum criterion for usability~\cite{sauro2011practical}, and a significant main effect was found ($\chi^2(5)$=22.65, p$<$.001). Post-hoc tests showed that semi-pinch with gaze-based area definition was rated higher than middle-pinch with both gaze-based (Z=3.86, p=.002) and hand-based (Z=3.18, p=.022) definitions. In addition, semi-pinch with hand-based area definition was rated higher than middle-pinch with gaze-based definition (Z=2.98, p=.044).

\subsection{Ranking \& Interview}
As in Figure~\ref{fig:QandRank} (B), semi-pinch with gaze-based area definition received the highest preference ranking (13), followed by micro-tap with gaze (6). Also, the semi-pinch with hand area definition was ranked second most often (9). In contrast, middle-pinch was consistently ranked low across both hand-based (12 ranked last) and gaze-based (9 ranked fifth) definitions. Similarly, the micro-tap with the hand-based definition was frequently placed among the lowest preferences. The rationale for the response on ranking is as follows:

\subsubsection{Multi-selection Mode Gesture}
Users found that semi-pinch generally provided the smoothest transition into dragging and confirmation with low cognitive overhead (P3, P12, P23, P30), though some participants reported over-sensitivity that caused unintended grouping (P27). Micro-tap was appreciated for its grip-like pose and lightweight release-to-confirm model (P4, P8, P10, P12), but some participants noted awkwardness, occasional misrecognition, and slower performance for very short selections (P11, P13, P27). Middle-pinch was often described as difficult and fatiguing, with frequent confusion at the confirmation stage and higher error rates (P2, P5, P9, P11, P30), though a few found it adaptable (P1) or easier for dragging (P8, P13).

\subsubsection{Area Selection Modality}
Several found hand-based grouping more comfortable and natural, aligning with a continuous interaction flow using hand gestures and movement (P3, P6, P12), while others favored gaze for faster targeting and reduced overall arm/shoulder load (P1, P10, P16, P18, P20, P25, P29). Preferences also shifted with fatigue or practice. For example, gaze became more favorable as arm fatigue accumulated during extended hand use (P4, P5, P28). However, gaze was not always perceived as lighter. Some participants noted eye or neck strain and fatigue caused by sustained fixation (P19, P26).


\section{Discussion}
\subsection{Mode-Switching}
While our overall results validate the feasibility of parallel multi-selection in overcoming the limitations of serial item-by-item addition, our analysis indicates a clear speed-accuracy trade-off among the quasi-modes, with each gesture expressing distinct strengths at different interaction phases. First, semi-pinch with gaze-based area definition was both the most preferred and efficient. The comments from the interview attributed this to its low transition cost, despite reports of occasional over-sensitivity. Quantitatively, semi-pinch yielded the fastest overall time with more false area activations than the other gestures; however, these errors were typically corrected easily. This finding extends the insights from PinchCatcher~\cite{kim2025pinchcatcher}, suggesting that the semi-pinch quasi-mode is effective for both parallel area selection and serial multi-selection. This convergence position could propose a possibility that semi-pinch is a strong candidate for a universal multi-selection modifier within the Gaze+Pinch interaction model.

On the other side of the spectrum, we find that the middle-pinch was least preferred overall. Participants mentioned difficulty, higher fatigue, and confusion in tracking their finger status around the area definition and transition phase. Lastly, the micro-tap's down-to-activate and release-to-confirm structure yielded the lowest rate of unintended area activations and clear functional separation between phases. However, it required greater time and hand movement, and occasional misrecognition was reported. As this difference also appeared with gaze-driven area definition, which does not use the hand for pointing, it may reflect the articulation of the gesture itself rather than imprecise hand control. The gesture is therefore advantageous when error avoidance and mode clarity are relevant.


\subsection{Area Selection Modality}
Contrary to the prior work, which found gaze would be faster for area selection~\cite{wagner2024eye, wagner2023fitts}, there were no significant differences between using either gaze or hand except in the largest layout (5×5), where the hand was slower and more error-prone than gaze. From a user's perspective, gaze-based area definition ranked higher in user preference and perceived usability. This is likely because hand-based area definition consistently required more hand movement than gaze across phases, especially for larger layouts. Further, within the hand-based method, hand movement and false area activations increased from 3×3 to 5×5, while the increase with gaze was much smaller for hand movement and absent for false area activations.

Results in error rate confirm this trend. Gaze yielded significantly fewer errors in the large-scale layout. As well, a three-way interaction further revealed specific cases, such as a semi-pinch at 3×3, where the hand caused more false activations than gaze. Collectively, gaze is generally advantageous for kinematic efficiency and error robustness under large layouts, whereas speed differences are negligible except when grouping in larger layouts.

\subsection{Seamless Integration with the Gaze+Pinch}
Semi-pinch exhibited the lowest mode transition cost to the default pinch action, given the nature of the concept, whereas middle-finger pinch and micro-tap both incurred longer transitions. This could be due to the cognitive demand of middle-pinch, which required finger discrimination between index and middle for confirmation, while the micro-tap forced a switch across gesture families (tap/fist to pinch). In contrast, the area-selection modality had little effect on transition latency, while layout density influenced performance at the largest scale (5x5 layout). Thus, these results indicate that minimizing gesture reconfiguration at the moment of confirmation is critical for low-cost mode transition. Taken together, these findings bridge the gap by demonstrating that specific auxiliary microgestures, most notably the semi-pinch, can be integrated into the standard Gaze+Pinch paradigm for seamless parallel multi-selection.

\subsection{Design Recommendations}
Based on these results, we recommend semi-pinch with gaze-driven area selection as the default. It was the fastest and most preferred technique, and its higher false activation rate is tolerable because errors were easily corrected. When errors are costly, as in destructive actions such as deletion, micro-tap is preferable because it produced the fewest false activations. Hand-driven area selection suits small areas or settings with many visual distractors that make gaze unreliable, whereas gaze is preferable for large areas. Middle-pinch was the least preferred and is best offered only as an alternative.


\section{Extension and Application Scenarios}
To complement our study, we present two application scenarios that demonstrate the use of the designed techniques and offer guidelines for real-world deployment.



\subsection{File Organization with Multi-Target Interaction}
To indicate the power of our area selection techniques, we show a file management scenario where users drag large numbers of files across folders (Figure~\ref{fig:application} (a)), inspired by prior work~\cite{kim2025pinchcatcher, pfeuffer2023palmgazer, israr2024stereohaptics}. We experimented with two variations for the subsequent manipulation after area selection. One using the Gaze+Pinch~\cite{pfeuffer2017gazeP}, and a new one using Look\&Drop~\cite{wagner2024eye}. Look\&Drop extends the Gaze+Pinch principle by allowing users to move targets with their gaze, creating an interesting dynamic for multi-target interaction. In particular, once users have an area selected, they can pinch and move all items by looking at the destination folder and releasing the pinch. This could provide a consistent, gaze-centered workflow: (1) area selection by gaze, then (2) move by gaze.

\subsection{Managing 3D Object Control}
\begin{figure}
  \includegraphics[width=\linewidth]{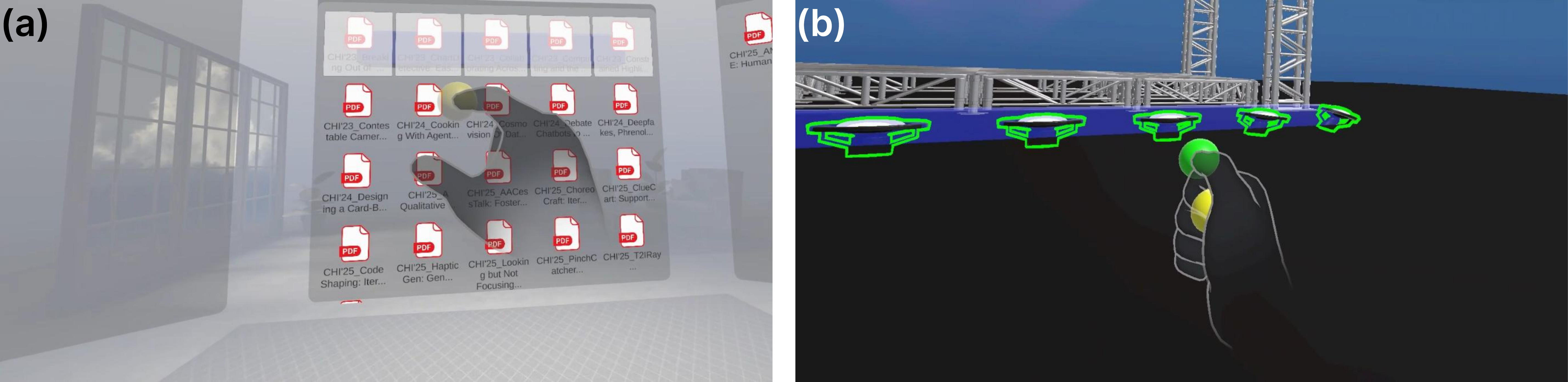} 
  \centering
  \caption{Application scenarios. (a) Rapid file management: Users sort files by grouping them via parallel multi-selection. (b) 3D target configuration: Users group multiple virtual lights for simultaneous adjustment. A direct-touch UI offering controls for parameters such as color and intensity appears after multi-selection.}
  \label{fig:application}
\end{figure}

Our study mainly focused on 2D windows, but we can also consider AreaCatcher for 3D manipulation (Figure~\ref{fig:application} (b)). Use cases include XR integrated into real-world contexts through AR, IoT, and AI~\cite{schenkluhn2024connecting, dogan2024augmented, liu2025reality}. We experimented with a light-management tool, where users can select several representations of lights, which then offer a directly touchable UI similar to~\cite{liu2025reality,liu2025glance}, and adjust their settings (e.g., color, intensity) simultaneously. Our experience with this application so far shows that the techniques readily extend to 3D space, opening an interesting future avenue of research and application design with multiple targets.

\section{Limitations \& Future work}
The current study primarily evaluated the proposed techniques within a 2D environment. Targets were also arranged in regular N×N grids within the FoV, so a single area selection always captured all of them without head movement, whereas real layouts are often irregular (e.g., uneven rows) and may require multiple selections or head movement. Moreover, complex 3D environments introduce depth-occlusion ambiguities, which necessitate additional interaction overhead such as spatial target search and the deselection of unintended distractors. Future work should explore these multi-selection interactions in full 3D spatial contexts. Also, while our investigation focused on parallel selection, established XR systems often require seamless transitions between various selection methods. Although our prototype application demonstrated preliminary integration of parallel selection with serial multi-selection and persistent mode-switching, the usability and efficiency of such unified workflows have not yet been investigated.

In addition, gesture recognition used fixed thresholds from prior work without calibration, which may have contributed to false activations and misrecognition. The quasi-modes also differed in the finger used, and since motor control varies across fingers~\cite{wolf2011taxonomy}, finger choice may have partly shaped the gesture effects. Lastly, our design adopts a quasi-mode approach driven by microgestures. Exploring alternative input modalities (e.g., NDH~\cite{surale2019experimental}, voice, drawing~\cite{fashimpaur2025squiggle}) could provide additional usability insights and interaction benefits for future applications.


\section{Conclusion}
AreaCatcher is an area selection technique that extends Gaze+Pinch for XR. We implemented six variants combining three quasi-mode microgestures with two area-selection modalities and evaluated their performance. Results show that semi-pinch enabled the fastest and most preferred interaction with low transition cost, though it suffered from more false activations; gaze-driven area selection was preferred and reduced errors in large layouts; and middle-pinch was consistently the least effective. These findings reveal important trade-offs between speed, stability, and physical effort, addressing a critical research gap by validating the compatibility of microgestures within standard Gaze+Pinch XR paradigms~\cite{pfeuffer2014gaze}. Our applications build on the seamless integration and indicate how the technique can be integrated with other UI methods. As such, our work advances understanding of how to expand the user's interaction repertoire toward faster and effortless large-scale file management and other multi-target activities.


\acknowledgments{This work was supported by the National Research Foundation of Korea grant (RS-2025-00521923) and the Institute of Information \& Communications Technology Planning \& Evaluation grant (IITP-RS-2025-02214780) funded by the Korea government.}


\bibliographystyle{abbrv-doi}

\bibliography{template}
\end{document}